\pdfoutput=1
\documentclass[10pt,twocolumn,letterpaper]{article}
\usepackage[letterpaper,textwidth=6.75in,textheight=9in,top=1in,columnsep=0.25in]{geometry}
\usepackage{times}
\usepackage[T1]{fontenc}
\usepackage{microtype}
\usepackage{graphicx}
\usepackage{booktabs}
\usepackage[round]{natbib}
\usepackage{xurl}
\usepackage[font=small,labelfont=it,labelsep=period,skip=6pt]{caption}
\usepackage[colorlinks=true,linkcolor=blue!50!black,citecolor=blue!50!black,urlcolor=blue!50!black,
  pdftitle={Verifiable Sampling for Large Language Models},
  pdfauthor={Ziqing Guo, Anthony Lawrence, Ziwen Pan},
  pdfkeywords={verifiable sampling, large language models, randomness beacons, Gumbel-max, verifiable inference}]{hyperref}

\usepackage{amsmath,amssymb,amsthm,mathtools}
\usepackage{xcolor}
\usepackage{enumitem}
\usepackage{seqsplit}
\usepackage{algorithm}
\usepackage{algorithmic}
\usepackage[capitalize,noabbrev]{cleveref}
\crefformat{section}{\S#2#1#3}
\Crefformat{section}{\S#2#1#3}
\crefformat{subsection}{\S#2#1#3}
\Crefformat{subsection}{\S#2#1#3}
\crefmultiformat{section}{\S\S#2#1#3}{ and~#2#1#3}{, #2#1#3}{ and~#2#1#3}

\newtheorem{theorem}{Theorem}
\newtheorem{lemma}[theorem]{Lemma}
\newtheorem{proposition}[theorem]{Proposition}
\newtheorem{corollary}[theorem]{Corollary}
\theoremstyle{definition}

\let\oldtextsc\textsc
\renewcommand{\textsc}[1]{\textnormal{\oldtextsc{#1}}}
\newcommand{\R}{\mathbb{R}}
\newcommand{\E}{\mathbb{E}}
\newcommand{\Prob}{\Pr}
\newcommand{\V}{\mathcal{V}}
\newcommand{\acc}{\mathcal{A}}
\newcommand{\tz}{\tilde z}
\newcommand{\tq}{\tilde q}
\newcommand{\ts}{\tilde s}
\newcommand{\VS}{VeriSample}
\newcommand{\fn}[1]{\texttt{#1}}
\newcommand{\yes}{\checkmark}
\newcommand{\no}{$\times$}
\DeclareMathOperator*{\argmax}{arg\,max}

\newcommand{\flaw}[1]{\textcolor{red!60!black}{// Flaw \##1}}

\makeatletter
\renewcommand{\@seccntformat}[1]{\csname the#1\endcsname.\hskip 0.6em}
\renewcommand\section{\@startsection{section}{1}{\z@}{-0.12in}{0.06in}{\large\bfseries\raggedright}}
\renewcommand\subsection{\@startsection{subsection}{2}{\z@}{-0.1in}{0.04in}{\normalsize\bfseries\raggedright}}
\renewcommand\paragraph{\@startsection{paragraph}{4}{\z@}{0.5ex plus 0.2ex}{-0.6em}{\normalsize\bfseries}}
\makeatother
\begin{document}
\twocolumn[
  \vskip 0.1in
  \hrule height 1pt
  \vskip 0.22in
  {\centering\Large\bfseries Verifiable Sampling for Large Language Models\par}
  \vskip 0.22in
  \hrule height 1pt
  \vskip 0.25in
  {\centering\bfseries Ziqing Guo \qquad Anthony Lawrence \qquad Ziwen Pan\par}
  % Affiliations and contact (fill in before posting):
  % \vskip 0.08in
  % {\centering\small Affiliation 1 \qquad Affiliation 2\par}
  % {\centering\small\texttt{corresponding.author@example.org}\par}
  \vskip 0.35in
]

{\centering\large\bfseries Abstract\par}
\vspace{0.03in}
\begin{quote}
We study how a third party can verify that an output of a large language model (LLM) was sampled without bias from the model and decoding settings to which it is attributed. This claim underlies benchmark scores, reinforcement-learning rollouts, and synthetic data, but it cannot currently be checked because the sampling randomness is private. We propose \VS{}, a protocol in which the prover, the party that runs the model, commits to the model, prompts, and settings before a public randomness beacon, optionally a quantum-certified one, releases the value that determines the sampling noise. A verifier then recomputes every token choice with one forward pass, using a margin $\delta$ that tolerates numerical differences between hardware and software stacks. We prove that this margin lets the prover bias its choice among outputs of $n$ tokens by at most a factor $e^{\delta n}$, independently of vocabulary size. We find that, on a small code model, \VS{} accepts every correctly sampled output and rejects every output produced with a self-chosen seed, a misreported temperature, a substituted model, or injected tokens.

\smallskip
\textbf{Keywords:} verifiable sampling, large language models, randomness beacons, Gumbel-max sampling, verifiable inference
\end{quote}

\begin{figure}[t]
\centering
\includegraphics[width=\columnwidth]{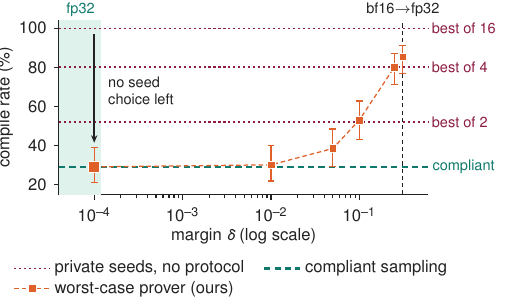}
\caption{Compile rate of the outputs a prover reports on 96 prompts, as a function of the verification margin $\delta$ (error bars are 95\% Wilson intervals). Without verification, reporting the best of $N$ private seeds raises the rate from 34\% to 100\% (dotted lines). Under \VS{}, a prover that exploits the margin as far as possible stays at the rate of correct (compliant) sampling for the margins used when prover and verifier compute at the same precision (shaded); larger margins are shown for reference (\cref{sec:results}).}
\label{fig:teaser}
\end{figure}

\section{Introduction}
\label{sec:intro}

Results obtained with large language models (LLMs) are statistics of random samples, and they are known to shift by several points when nothing but the random seed changes, a phenomenon commonly referred to as \emph{seed variance}~\citep{hochlehnert2025sober,bouthillier2021accounting}. Because the seed and every random number derived from it remain private to the party that ran the model, a reader cannot tell whether a reported output is a typical sample or the most favorable of many. We are therefore interested in \emph{whether a third party can verify that a reported output is an unbiased random draw from a stated model and decoding configuration}, without trusting the party that produced it and without reproducing its computation bit for bit. This question becomes more pressing as samples are increasingly produced by parties other than those who rely on them: authors report pass@$k$ scores computed on their own hardware~\citep{chen2021codex}, inference providers return completions through an API, and untrusted workers in decentralized training return rollouts whose rewards drive model updates~\citep{primeintellect2025intellect2}.

We draw broad inspiration from verifiable inference, which lets a client check that a provider executed the claimed model. Most such methods, however, certify the computation that produces the logits and stop there: zero-knowledge proofs take up to 15 minutes for one inference of a 13-billion-parameter model~\citep{sun2024zkllm}, and activation hashes such as TOPLOC compress hidden states into 258 bytes per 32 tokens~\citep{ong2025toploc}, but neither constrains which token is chosen from the logits. Disclosing the randomness is the most common general remedy, and it is rarely sufficient. A published seed still permits \emph{seed selection}, in which a prover samples many times and reports the outcome it prefers,\footnote{If a single sample satisfies a property with probability $0.3$, the best of 16 independent samples satisfies it with probability $1-0.7^{16}\approx99.7\%$. In our experiments (\cref{sec:results}), selecting among 16 private seeds raises the compile rate of reported code from 34\% to 100\%.} and a private hardware random number generator, proposed against attacks that hijack the generator to force chosen tokens~\citep{you2026seedhijack}, produces bits that no other party can check.

\begin{figure}[t]
\centering
\includegraphics[width=\columnwidth]{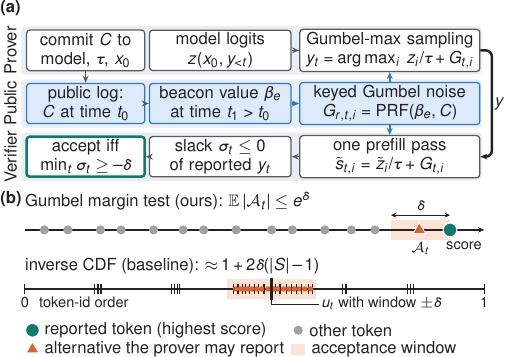}
\caption{\VS{}. (a)~The prover publishes a commitment $C$ before the beacon value $\beta_e$ exists; $\beta_e$ and $C$ key the Gumbel noise, and any verifier recomputes the scores with one forward pass and accepts if every reported token is within a margin $\delta$ of the maximum. (b)~At one decoding step, the Gumbel margin test admits at most $e^{\delta}$ tokens in expectation for any vocabulary, whereas verifying inverse-CDF samples admits every token whose interval meets a window of width $2\delta$.}
\label{fig:protocol}
\end{figure}

We introduce \textbf{\VS{}}, a general protocol for \emph{verifiable sampling} that turns the randomness of a generation into public evidence. The key insight is that randomness does not need to be certified after the fact if the prover never controls it: the prover first fixes what will be sampled, and only then does the randomness come into existence, outside its reach.

As \cref{fig:protocol} shows, the prover publishes a commitment to the model weights, the prompts, and the decoding configuration, and afterwards reads a fresh value from a public randomness beacon, which may be a threshold beacon such as drand~\citep{drand} or a beacon certified by quantum non-locality~\citep{kavuri2025traceable}. This value keys a pseudorandom function that assigns a Gumbel variable to every request, position, and token. Each token is then drawn by Gumbel-max sampling~\citep{gumbel1954statistical,maddison2014astar} under this public noise, so that the sampled token is a deterministic function of the logits, and a verifier that holds the weights can recompute every choice with a single teacher-forced forward pass.

Keyed Gumbel noise is not new in itself: it underlies distortion-free watermarks for LLM text~\citep{aaronson2022watermark,kuditipudi2023robust}. However, a watermark keeps its key secret and detects generated text statistically, whereas \VS{} publishes the key after a commitment and checks every token. A second challenge is numerical. A verifier does not reproduce the prover's logits exactly across hardware and software stacks~\citep{he2025nondeterminism}, so it must accept near misses, and every accepted near miss is a choice available to an adversarial prover. \VS{} therefore verifies with a \emph{margin test} on the Gumbel scores, and a central part of this work is to quantify what such a margin costs.

We evaluate \VS{} on a transformer code model under six numerical execution environments that differ in precision, reduction order, and quantization. We measure the logit error between environments, the number of tokens that the margin test admits, the advantage of a worst-case prover on a concrete objective, and the detection of four manipulations. We compare against private seed selection and against the verification of inverse-CDF samples, the sampler that most inference stacks use.

We find that \VS{} accepts every correctly sampled output in all 24 combinations of prover environment, verifier environment, and temperature that we test, once the margin is set from the measured numerical error. Crucially, when the verifier computes at the same numerical precision as the prover, even a prover that searches all outputs the verifier would accept gains no advantage over sampling as prescribed, whereas a prover without the protocol that samples each prompt under 16 private seeds and keeps the best result lifts the compile rate of its reported programs from 34\% to 100\% (\cref{fig:teaser}). Outputs generated under a seed of the prover's choosing, a temperature other than the stated one, a smaller model, or forced tokens are all rejected, typically within the first few tokens.

Finally, we show that these observations follow from a simple analysis. If the logits of prover and verifier differ by at most $\eta$, a margin of $2\eta/\tau$ at temperature $\tau$ accepts every correctly sampled output; the margin test admits at most $e^{\delta}$ tokens per step for any vocabulary size, whereas inverse-CDF verification admits a number that grows with the vocabulary; and no adaptive prover can raise the probability of reporting an output with a property of its choice by more than a factor $e^{\delta n}$ for outputs of $n$ tokens. The same bound also identifies the operating regime of the method: verification within a precision class, where $\delta n$ is far below one and the output is effectively determined by the beacon.

\section{Verifiable Sampling}
\label{sec:method}

Consider a language model $\mathcal{M}$ that maps a prefix $x$ to logits $z(x)\in\R^{V}$ over a vocabulary of size $V$, and a decoding configuration with temperature $\tau$ and output length $n$, so that the next token is distributed as $p(\cdot\mid x)=\fn{softmax}(z(x)/\tau)$. A \emph{prover} runs $\mathcal{M}$ on a prompt $x_0$ and reports an output $y=(y_1,\dots,y_n)$. A \emph{verifier} holds the same weights but executes on its own stack, so its logits $\tz$ differ from the prover's; we say that the verifier is \emph{$\eta$-faithful} if $\|\tz(x)-z(x)\|_\infty\le\eta$ on every prefix of the transcript. We call a prover \emph{compliant} if it samples every token from $p$ with the prescribed randomness.

We would like a verification procedure that accepts every compliant transcript under $\eta$-faithful execution, that costs far less than generation, and that leaves an adaptive prover little freedom to choose what it reports. We measure this freedom for a strategy $\mathcal{P}$ and a property $f$ of the output, such as ``the code compiles'', by the \emph{selection power}
\[
\Lambda_f(\mathcal{P})=\frac{\Prob[\text{$\mathcal{P}$ reports an accepted $y$ with $f(y)$}]}{\Prob_{y\sim\tq}[f(y)]},
\]
where $\tq$ is the verifier's model distribution. Compliant sampling has $\Lambda_f\approx1$, whereas reporting the best of $N$ private runs has $\Lambda_f\approx N$ when $f$ is rare.

\begin{algorithm}[t]
\caption{\VS{}}
\label{alg:vs}
\begin{algorithmic}[1]
\REQUIRE model $\mathcal{M}$ with weight hash $h$, configuration $c=(\tau,n)$, prompts $\{x_0^{(r)}\}$, beacon $B$, margin $\delta$
\STATE \textbf{Prover:}
\STATE $C\leftarrow\fn{hash}(h,c,\{\fn{hash}(x_0^{(r)})\}_r)$; publish $C$
\STATE $e\leftarrow$ next beacon epoch; $K\leftarrow\fn{hmac}(B(e),C)$
\FOR{each request $r$ and $t=1$ {\bfseries to} $n$}
  \STATE $G\leftarrow\fn{gumbel}(\fn{prf}(\fn{hmac}(K,r),t))$
  \STATE $y_t^{(r)}\leftarrow\argmax_i\; z_i(x_0^{(r)},y_{<t}^{(r)})/\tau+G_i$
\ENDFOR
\STATE report $C$, $e$, and every $y^{(r)}$
\STATE \textbf{Verifier:}
\STATE check that $C$ was logged before epoch $e$ and opens to $(h,c,\{\fn{hash}(x_0^{(r)})\}_r)$
\FOR{each request $r$}
  \STATE $\tz\leftarrow\mathcal{M}(x_0^{(r)},y_{1:n-1}^{(r)})$ \COMMENT{one forward pass}
  \FOR{$t=1$ {\bfseries to} $n$}
    \STATE $\ts_i\leftarrow\tz_{t,i}/\tau+G_i$, with $G$ recomputed as above
    \STATE $\sigma_t\leftarrow\ts_{y_t}-\max_i\ts_i$ \COMMENT{slack, $\le0$}
    \IF{$\sigma_t<-\delta$}
      \STATE {\bfseries return} \fn{reject}
    \ENDIF
  \ENDFOR
\ENDFOR
\STATE {\bfseries return} \fn{accept}
\end{algorithmic}
\end{algorithm}

\begin{algorithm}[t]
\caption{An alternate scheme that discloses a seed and verifies inverse-CDF samples, shown for contrast with \cref{alg:vs}. Its three flaws are discussed in the text.}
\label{alg:alt}
\begin{algorithmic}[1]
\REQUIRE model $\mathcal{M}$, prompt $x_0$, tolerance $\delta$
\STATE prover picks a seed $s$ \hfill\flaw{1}
\FOR{$t=1$ {\bfseries to} $n$}
  \STATE $u_t\leftarrow\fn{prng}(s,t)$
  \STATE $y_t\leftarrow$ token whose interval in the cumulative distribution of $p(\cdot\mid x_0,y_{<t})$ contains $u_t$
\ENDFOR
\STATE report $s$ and $y$
\STATE verifier recomputes the intervals from $\tz$ and accepts $y_t$ if its interval meets $(u_t-\delta,u_t+\delta)$ \hfill\flaw{2}
\STATE $\delta$ is taken from the stack the prover declares \hfill\flaw{3}
\end{algorithmic}
\end{algorithm}

\VS{} (\cref{alg:vs}) achieves these goals with three simple design choices, which are best understood against the deceptively similar scheme in \cref{alg:alt}. First, the prover \emph{commits before the randomness exists}. It publishes a commitment $C$ to the weights, the configuration, and the prompts in a public, append-only log, and the noise is keyed by the first value $\beta_e=B(e)$ that a public randomness beacon releases afterwards. In \cref{alg:alt}, the prover picks its own seed (Flaw~\#1), so every reported output is a valid sample for \emph{some} seed and seed selection is undetectable; in \VS{}, the prover cannot choose prompts, request identifiers, or configuration as a function of the randomness.

Second, the prover samples by \emph{Gumbel-max under keyed noise}. If $G_1,\dots,G_V$ are independent standard Gumbel variables, $\argmax_i(z_i/\tau+G_i)$ is an exact sample from $p$, so the model and the decoding loop are unchanged and only the source of the noise is replaced. Once the noise is fixed, checking a token reduces to comparing scores, and logit error perturbs each score by at most $\eta/\tau$, so tolerance only matters for tokens whose scores are nearly tied with the maximum. \cref{alg:alt} instead verifies inverse-CDF samples, for which the verifier must accept every token whose interval lies within the tolerance of $u_t$ (Flaw~\#2); the cumulative distribution of an LLM contains thousands of tiny intervals, so even a small tolerance covers many tokens (\cref{fig:protocol}b).

Third, the \emph{verifier fixes the margin}. It measures the logit error $\hat\eta$ between the declared prover stack and its own on public calibration prompts and sets $\delta=2\kappa\hat\eta/\tau$ with a safety factor $\kappa$. If the tolerance followed the prover's declaration (Flaw~\#3), a prover could declare a low-precision stack to obtain a larger tolerance and, as shown below, more freedom. Verification itself needs one teacher-forced forward pass per transcript, and the transcript carries only 32 bytes for $C$ and a beacon round number beyond the generated text.\footnote{Recording the noise instead would be costly, since Gumbel-max sampling uses one random number per vocabulary entry per token. At 32 bits each, this amounts to 32\,KB per generated token for our vocabulary of 8{,}192 tokens and to 0.5\,MB per token for the 128{,}256-token vocabulary of Llama~3.} \cref{app:methods} specifies the commitment and the key schedule, and \cref{app:negative} compares each design choice with the alternative it replaces.

\paragraph{Guarantees.} Let $\tq_t=\fn{softmax}(\tz_t/\tau)$, and let $\acc_t(\delta)=\{i:\ts_{t,i}\ge\max_j\ts_{t,j}-\delta\}$ be the set of tokens that the verifier accepts at step $t$. We analyze the margin test under the assumption that the noise is independent standard Gumbel and independent of everything the prover fixed before the beacon value appeared;\footnote{This \emph{ideal-noise model} is justified if the key derivation is modeled as a random oracle on an input that contains the beacon value, which is unpredictable when the commitment is fixed. Standard pseudorandom-function security does not suffice here, because the derived key becomes public once the beacon value is published.} proofs are in \cref{app:proofs}.

\begin{theorem}[Completeness]
\label{thm:completeness}
If the prover follows \cref{alg:vs} and the verifier is $\eta$-faithful, then every slack satisfies $\sigma_t\ge-2\eta/\tau$, so the verifier accepts with probability one whenever $\delta\ge2\eta/\tau$.
\end{theorem}

\begin{lemma}[Vocabulary-free ambiguity]
\label{lem:ambiguity}
For any fixed prefix, $\Prob[i\in\acc_t(\delta)]\le e^{\delta}\,\tq_{t,i}$ and hence $\E\,|\acc_t(\delta)|\le e^{\delta}$.
\end{lemma}

\begin{proposition}[Inverse-CDF ambiguity]
\label{prop:invcdf}
In \cref{alg:alt}, the expected number of acceptable tokens at step $t$ is at most $1+2\delta(|S_t|-1)$, where $S_t$ is the support of $\tq_t$, with equality when $\delta\le\frac12$ and the first and last tokens in the order have probability at least $\delta$.
\end{proposition}

\begin{theorem}[Selection bound]
\label{thm:selection}
Fix a committed request and suppose the verifier's logits are a deterministic function of the prefix. For every property $f$ and every prover strategy $\mathcal{P}$, including strategies that see all noise before choosing, $\Lambda_f(\mathcal{P})\le e^{\delta n}$.
\end{theorem}

Under \VS{}, a prover's options are thus worth at most an effective best of $e^{\delta n}$ runs, and with bit-exact execution the output is fully determined by the beacon. The bound relies on three assumptions that the protocol makes explicit: the beacon value is unpredictable before it is published, the log makes every commitment visible, and every committed request is reported, since a prover that commits one prompt under $N$ request identifiers and reports only the best output would otherwise recover the best of $N$. Corollaries for token injection and for multiple commitments, and extensions to variable-length outputs, are given in \cref{app:proofs,app:extensions}. \cref{app:pq} gives post-quantum instantiations of the beacon and the log, and \cref{app:checklist} summarizes deployment.

\section{Verifying Samples Across Execution Stacks}
\label{sec:setup}

Whether verifiable sampling is practical depends on quantities that the analysis leaves open: how large the logit error is between realistic execution stacks, how many tokens a margin admits on a real model, and what an adversarial prover can extract from them. We therefore design our evaluation around the numerical differences between prover and verifier.

\subsection{Tasks}
\label{sec:tasks}

We train a decoder-only transformer on 22.0\,MB of Python source code (4 layers, width 256, a byte-level BPE vocabulary of 8{,}192 tokens, 5.29M parameters, held-out loss 2.74 nats per token). We use a model trained for this study, rather than a public checkpoint, so that every operation of the prover and the verifier runs in our own code and every numerical difference is one that we declare. Prompts are 32-token windows of held-out code that end at the colon of a \fn{def} header line, so that the model must write a function body. \cref{app:details} gives the remaining details.

\textbf{Completeness.} For each temperature $\tau\in\{1.0,0.7\}$ and each prover environment, we generate 64 tokens for 96 test prompts and verify every transcript in six verifier environments. We report the logit error, the slack of compliant transcripts, and the false-rejection rate as a function of the margin.

\textbf{Ambiguity.} At each of the 6{,}144 generated positions, we count the tokens that a verifier would accept at margins from $10^{-6}$ to $1$, which measures the per-step freedom that \cref{lem:ambiguity} and \cref{prop:invcdf} bound.

\textbf{Selection.} We give the prover a concrete objective: to report function bodies that compile. A completion of 24 tokens succeeds if the header and every complete generated line parse as Python, and we report the fraction of 96 prompts for which the reported output succeeds.

\textbf{Detection.} We generate 48-token transcripts for 96 prompts under four manipulations and one deployment variant and verify them at $\delta=10^{-2}$: a self-chosen seed that ignores the beacon; sampling at $\tau=0.7$ while claiming $\tau=1.0$; sampling from a 1.46M-parameter substitute model with the correct beacon noise; forcing the four-token payload \fn{os.system(} at positions 9 to 12; and int8 weights claimed as fp32.

\subsection{Methods and Baselines}
\label{sec:baselines}

All inference runs in our own NumPy implementation. The prover decodes incrementally with a key--value cache and the verifier uses one teacher-forced forward pass, so the two perform different arithmetic even at equal precision. We compare the following environments, methods, and baselines.

\textbf{Execution environments.} We implement six environments that differ only in arithmetic: fp64; fp32; fp32-splitk, which accumulates each matrix product in 64-wide chunks in reverse order to emulate a different reduction order; bf16 and fp16, which round weights and the output of every matrix product, attention, and normalization; and int8, which applies per-channel weight-only quantization. We refer to fp64, fp32, and fp32-splitk as the fp32 \emph{precision class}.

\textbf{\VS{}.} We instantiate \cref{alg:vs} with drand round 6613233 as the beacon value, HMAC-SHA256~\citep{bellare1996hmac} for key derivation, and ChaCha20~\citep{bernstein2008chacha} for the noise.\footnote{The drand value serves as a fixed public randomness source. The experiments exercise sampling and verification; the order of commitment and beacon value is enforced by the public log.} For each configuration we estimate $\hat\eta$ as the largest logit error on 32 separate calibration prompts and report the margin $\hat\delta=2\hat\eta/\tau$; we recommend $\delta=2\hat\delta$, that is, $\kappa=2$.

\textbf{Private seeds.} Without the protocol, the prover samples each prompt with $N$ seeds of its own choice and reports the best outcome.

\textbf{Worst-case prover.} Under \VS{}, the noise is fixed, and the strongest prover is one that explores every output the verifier would accept. We run a depth-first search over all continuations within margin $\delta$, using the verifier's own fp64 logits, and stop at the first one that compiles. The search is capped at 1{,}500 nodes per prompt, so its success rate is a lower bound.

\textbf{Inverse-CDF verification.} We verify inverse-CDF samples on the token-identifier order with a tolerance $\delta$ on the uniform number, as in \cref{alg:alt}.

\textbf{Empirical margin.} As an alternative to calibrating the logit error, we set the margin to 1.5 times the worst slack observed on the calibration prompts.

\section{Results and Discussion}
\label{sec:results}

\begin{table}[t]
\caption{Logit error and slack for an fp32 prover at $\tau=1.0$ (96 transcripts of 64 tokens). $\hat\eta$: calibrated logit error; $\hat\delta=2\hat\eta/\tau$; worst: largest $-\sigma_t$ on test transcripts; ${>}0$: percentage of transcripts with any nonzero slack; FR: percentage of false rejections at $\hat\delta$. \cref{tab:numerics-full} reports all 24 configurations.}
\label{tab:numerics}
\centering
\small
\setlength{\tabcolsep}{2.2pt}
\begin{tabular}{lccccc}
\toprule
Verifier & $\hat\eta$ & $\hat\delta$ & Worst & ${>}0$ & FR\\
\midrule
fp64 & $1.2\times10^{-5}$ & $2.4\times10^{-5}$ & 0 & 0.0 & \textbf{0}\\
fp32 & $1.3\times10^{-5}$ & $2.5\times10^{-5}$ & 0 & 0.0 & \textbf{0}\\
fp32-splitk & $1.3\times10^{-5}$ & $2.7\times10^{-5}$ & 0 & 0.0 & \textbf{0}\\
bf16 & $1.5\times10^{-1}$ & $3.1\times10^{-1}$ & $3.7\times10^{-2}$ & 24.0 & \textbf{0}\\
fp16 & $1.7\times10^{-2}$ & $3.4\times10^{-2}$ & $7.5\times10^{-3}$ & 4.2 & \textbf{0}\\
int8 & $1.9\times10^{-1}$ & $3.8\times10^{-1}$ & $1.0\times10^{-1}$ & 39.6 & \textbf{0}\\
\bottomrule
\end{tabular}
\end{table}

\begin{table}[t]
\caption{Compile rate of reported outputs (96 prompts, 24 tokens). Left: best of $N$ private seeds. Right: worst-case prover under \VS{} at margin $\delta$, with the plug-in bound $e^{\delta n}p_0$, where $p_0=29.2\%$ is the rate under compliant sampling with the committed noise (--: above 100\%). $\delta=0.31$ is the calibrated margin for bf16-to-fp32 verification.}
\label{tab:selection}
\centering
\small
\setlength{\tabcolsep}{4pt}
\begin{tabular}{cc@{\hspace{1.2em}}ccc}
\toprule
\multicolumn{2}{c}{Private seeds} & \multicolumn{3}{c}{\VS{}}\\
\cmidrule(r){1-2}\cmidrule(l){3-5}
$N$ & Rate (\%) & $\delta$ & Rate (\%) & Bound (\%)\\
\midrule
1 & 34.4 & $10^{-4}$ & \textbf{29.2} & 29.2\\
2 & 52.1 & $10^{-2}$ & 30.2 & 37.1\\
4 & 80.2 & $0.05$ & 38.5 & 96.8\\
8 & 92.7 & $0.10$ & 53.1 & --\\
16 & 100.0 & $0.25$ & 80.2 & --\\
 & & $0.31$ & 85.4 & --\\
\bottomrule
\end{tabular}
\end{table}

\begin{figure*}[t]
\centering
\begin{minipage}[t]{0.47\textwidth}
\centering
\includegraphics{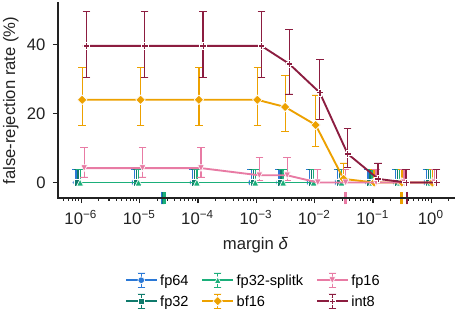}\\[-2pt]
{\small (a)}
\end{minipage}\hfill
\begin{minipage}[t]{0.5\textwidth}
\centering
\includegraphics{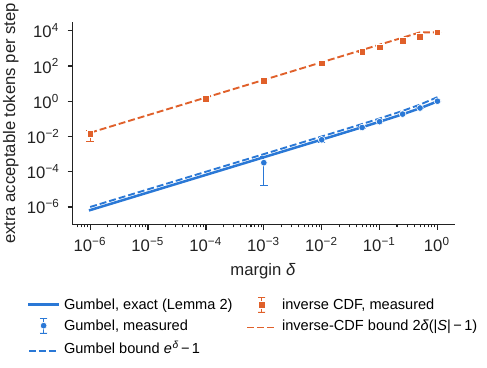}\\[-2pt]
{\small (b)}
\end{minipage}
\caption{(a)~False-rejection rate of compliant fp32 transcripts at $\tau=1.0$ as a function of the margin, for each verifier environment (96 transcripts per point; error bars are 95\% Wilson intervals; points are offset horizontally for legibility). Ticks below the axis mark the calibrated margin $\hat\delta$, and every curve reaches zero before its tick. (b)~Extra acceptable tokens per step at $\tau=1.0$ over 6{,}144 positions (error bars are 95\% confidence intervals of the mean). The Gumbel margin test follows \cref{lem:ambiguity}, while inverse-CDF verification grows as $2\delta(|S|-1)$, about four orders of magnitude higher; Gumbel markers are absent at margins where no ambiguous step occurred.}
\label{fig:results}
\end{figure*}

\cref{tab:numerics,tab:selection} and \cref{fig:results} report our main results. We explore several observations from these experiments and return to the detection task in \cref{sec:analysis}.

\textbf{Observation 1: Within a precision class, compliant transcripts verify exactly.} For fp64, fp32, and fp32-splitk verifiers, the logit error with respect to an fp32 prover is about $10^{-5}$, and none of the $3\times2\times6{,}144$ verified test tokens has nonzero slack: the reported token is always the verifier's exact maximum (\cref{tab:numerics}). In our implementation, neither the reduction order nor the difference between cached decoding and a full forward pass therefore changes a sampled token at fp32, which suggests that same-precision verification can operate at margins that are negligible in the sense of \cref{thm:selection}.

\textbf{Observation 2: Margins calibrated from the logit error reject no compliant transcript, and a safety factor of two places them within \cref{thm:completeness}.} The margin $\hat\delta$ produces no false rejection in any of the 24 prover--verifier--temperature configurations (\cref{fig:results}a) and exceeds the worst observed slack by a factor of 3.8 to 9.0. Notably, the logit error varies between prompts, exceeding the calibration estimate $\hat\eta$ by up to 44\% on test prompts, and a safety factor of $\kappa=2$ covers this variation, so that the hypothesis of the theorem holds on all test data. Calibrating from the logit error is also more reliable than the tighter empirical margin, which rejects 14.6\% of compliant fp32-to-bf16 transcripts at $\tau=0.7$.

\textbf{Observation 3: The Gumbel margin test admits orders of magnitude fewer alternative tokens than inverse-CDF verification.} The Gumbel measurements follow the exact expression behind \cref{lem:ambiguity} and stay below $e^{\delta}$ (\cref{fig:results}b). At $\delta=0.01$, the margin test accepts $1.0065$ tokens per step on average, whereas inverse-CDF verification accepts $145.9$, close to the $164.8$ that \cref{prop:invcdf} predicts. The extra freedom thus differs by a factor of $2.2\times10^{4}$, about $2.7V$, and at $\delta=0.1$ only 6.5\% of steps are ambiguous under the margin test compared with 71\% under inverse CDF. Independence from $V$ follows from the analysis; our measurements use a vocabulary of 8{,}192 tokens.

\textbf{Observation 4: \VS{} removes the advantage of seed selection under same-precision verification.} Private seed selection is highly effective: the per-seed compile rate is $32.9\%\pm5.0\%$, and the best of 16 seeds reaches 100\% (\cref{tab:selection}). Under \VS{} at $\delta=10^{-4}$, which exceeds the recommended fp32 margins of $4.8$ to $7.6\times10^{-5}$, the worst-case prover finds no alternative output for 95 of 96 prompts and obtains exactly the 29.2\% of compliant sampling; at $\delta=0.01$ it succeeds on one additional prompt. The plug-in bound of \cref{thm:selection} is close to the observed rate at these margins.

\textbf{Observation 5: Selection power grows with the margin, which makes the precision class the natural unit of verification.} Between an fp32 prover and a bf16 or int8 verifier, the logit error is $0.15$ to $0.27$, four orders of magnitude above its value within the fp32 class, and 24\% to 45\% of compliant transcripts contain at least one token that is not the verifier's maximum; bf16 verifying bf16 differs by up to $0.125$, because decoding and the forward pass round differently. At $\delta=0.31$, the calibrated margin for bf16-to-fp32 verification, the worst-case prover reaches 85.4\%, between the best of 4 and the best of 8 private seeds. We hypothesize that this difference reflects rounding at 16-bit precision rather than our small model. A verifier should therefore run in the prover's precision class, where the margin is small enough for \cref{thm:selection} to be tight.

\textbf{Observation 6: The selection bound tracks the regime in which verification is useful.} Across all margins, the measured success of the worst-case prover is consistent with \cref{thm:selection}: it is indistinguishable from compliant sampling when $\delta n\ll1$, and it rises toward the rates of private seed selection only once $\delta n$ exceeds one, while remaining well below the worst case $e^{\delta n}$ (\cref{fig:teaser}). The quantity $\delta n\log_2e$, an upper bound on the expected number of bits of prover choice per output, is therefore a simple figure that a study can report alongside its results.

\section{Analyses of Rejected Transcripts and Cost}
\label{sec:analysis}

Even without a proof system, \VS{} separates compliant from manipulated transcripts within a few tokens. We examine where rejections occur and what the protocol costs.

\begin{figure}[t]
\centering
\includegraphics[width=\columnwidth]{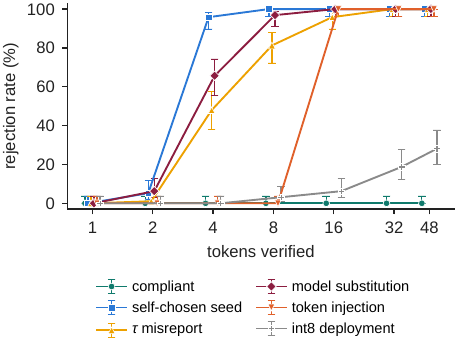}
\caption{Rejection rate as a function of the number of verified tokens ($\delta=10^{-2}$, 96 transcripts each; error bars are 95\% Wilson intervals; points are offset horizontally for legibility). No compliant transcript is rejected, and the four manipulations are rejected in every transcript by token 32, with median first rejections at tokens 3 to 9.}
\label{fig:attacks}
\end{figure}

\textbf{Where manipulated transcripts are rejected.} No compliant transcript is rejected, and all four manipulations are rejected in 96 of 96 transcripts at $\delta=10^{-4}$, $10^{-2}$, and $10^{-1}$ alike (\cref{fig:attacks}). The median first rejection occurs at token 3 for a self-chosen seed, token 5 for a misreported temperature, and token 4 for model substitution; no transcript is rejected at the first token, which opens the function body and is nearly deterministic. In the substitution case, the smaller model samples with the correct beacon noise and agrees with the claimed model on 14.4\% of tokens, which is insufficient for acceptance. Notably, this is the manipulation that hidden-state verification cannot detect when the claimed model is used only to compute the proof on the substituted tokens~\citep{ong2025toploc}. Token injection is always rejected at the first forced token: the model assigns the payload a median probability of $10^{-9.5}$, and an injected payload is accepted with probability at most $e^{\delta k}$ times its model probability (\cref{app:proofs}). An int8 deployment claimed as fp32 is rejected in 41.7\%, 28.1\%, and 0\% of transcripts at the three margins; quantization is a different execution environment and not a sampling manipulation, and whether it should pass is a policy choice that the margin encodes.

\textbf{Cost of sampling and verification.} On a two-core CPU, deriving the 8{,}192 keyed Gumbel variables for one position takes 76\,$\mu$s. Generating 32 transcripts of 64 tokens takes 3.34\,s with keyed noise and 3.46\,s with NumPy's own generator in single runs, so keyed noise costs about as much as local random number generation. Verification, including the derivation of the noise, takes 2.41\,s, or 0.72 times the generation time, and it can be applied to a random subset of transcripts.

\section{Related Works}
\label{sec:related}

\textbf{Verifiable inference.} Cryptographic approaches prove that a committed network produced given outputs, from interactive proofs for small networks~\citep{ghodsi2017safetynets} to zero-knowledge proofs for LLM inference~\citep{sun2024zkllm} and for whole evaluations~\citep{south2024verifiable}. Activation-based approaches avoid proofs: SVIP trains a proxy on hidden states~\citep{sun2024svip}, and TOPLOC hashes top-$k$ activations with tolerance to numerical noise~\citep{ong2025toploc}, explicitly leaving the sampling step out of scope. INTELLECT-2 adds statistical checks on sampled tokens, such as a minimum end-of-sequence probability of $0.1$ at termination~\citep{primeintellect2025intellect2}, and Verifiable Dropout proves the derivation of training-time dropout masks in a zero-knowledge virtual machine~\citep{lee2025verifiabledropout}. \VS{} differs from these works in that it certifies the step after the logits, the choice of token, with a bound on what a strategic prover can achieve; it composes with any of them, since they can certify the logits that \VS{} takes as input.

\textbf{Public randomness and keyed sampling.} Randomness beacons publish unpredictable values at fixed intervals: drand derives one every 30 seconds from threshold signatures~\citep{drand}, the NIST beacon defines a signed, hash-chained format~\citep{kelsey2019beacon}, and quantum certification removes trust in the generator through Bell tests~\citep{kavuri2025traceable} or random-circuit sampling~\citep{aaronson2023certified,liu2025certified}. \citet{you2026seedhijack} show that a hijacked generator forces chosen tokens with 99.6\% success on GPT-2 and defend with a private quantum generator. Gumbel-max sampling with pseudorandom noise underlies distortion-free watermarks~\citep{aaronson2022watermark,kuditipudi2023robust,christ2024undetectable}, related schemes bias logits with a keyed partition of the vocabulary~\citep{kirchenbauer2023watermark}, and shared randomness makes speculative decoding~\citep{leviathan2023speculative,chen2023speculative} independent of the draft model~\citep{daliri2024coupling}. Batch-invariant kernels~\citep{he2025nondeterminism} and reporting standards~\citep{coqueret2026randomness} address reproducibility. \VS{} differs from these works in that the randomness is public and fixed only after a commitment, every token is checked deterministically, and the freedom left by numerical tolerance is bounded.

\section{Conclusion}
\label{sec:conclusion}

We introduced \VS{}, a general protocol that makes sampled LLM outputs checkable by a third party. By fixing the sampling randomness with a public beacon after a commitment and sampling with keyed Gumbel noise, \VS{} reduces verification to a single forward pass, and the tolerance that numerical error requires costs a prover-controlled factor of at most $e^{\delta n}$, independent of the vocabulary. We find that calibrated margins reject no compliant transcript, that same-precision verification removes the advantage of seed selection, and that four manipulations are detected in every transcript. Because \VS{} leaves models and decoding loops unchanged, we believe that it can serve as a building block for checkable evaluation results, auditable decentralized training, and synthetic data with verifiable provenance, and we look forward to future work that establishes these properties at scale.

\section*{Impact Statement}

This paper presents a method for verifying that LLM outputs were sampled as claimed. We expect its main effect to be more trustworthy reported results and safer use of untrusted compute. Verification requires publishing the transcripts and the randomness of a generation, so transcripts should be released only when this is acceptable for the prompts involved.

\bibliographystyle{plainnat}
\bibliography{refs}

@inproceedings{ong2025toploc,
  title     = {{TOPLOC}: A Locality Sensitive Hashing Scheme for Trustless Verifiable Inference},
  author    = {Ong, Jack Min and Di Ferrante, Matthew and Pazdera, Aaron and Garner, Ryan and Jaghouar, Sami and Basra, Manveer and Ryabinin, Max and Hagemann, Johannes},
  booktitle = {Proceedings of the 42nd International Conference on Machine Learning (ICML)},
  series    = {PMLR},
  volume    = {267},
  year      = {2025}
}

@article{primeintellect2025intellect2,
  title   = {{INTELLECT-2}: A Reasoning Model Trained Through Globally Decentralized Reinforcement Learning},
  author  = {{Prime Intellect Team} and Jaghouar, Sami and Mattern, Justus and Ong, Jack Min and Straube, Jannik and Basra, Manveer and others},
  journal = {arXiv preprint arXiv:2505.07291},
  year    = {2025}
}

@article{sun2024svip,
  title   = {{SVIP}: Towards Verifiable Inference of Open-source Large Language Models},
  author  = {Sun, Yifan and Li, Yuhang and Zhang, Yue and Jin, Yuchen and Zhang, Huan},
  journal = {arXiv preprint arXiv:2410.22307},
  year    = {2024}
}

@inproceedings{sun2024zkllm,
  title     = {{zkLLM}: Zero Knowledge Proofs for Large Language Models},
  author    = {Sun, Haochen and Li, Jason and Zhang, Hongyang},
  booktitle = {Proceedings of the ACM SIGSAC Conference on Computer and Communications Security (CCS)},
  year      = {2024}
}

@article{south2024verifiable,
  title   = {Verifiable Evaluations of Machine Learning Models using {zkSNARKs}},
  author  = {South, Tobin and Camuto, Alexander and Jain, Shrey and Nguyen, Shayla and Mahari, Robert and Paquin, Christian and Morton, Jason and Pentland, Alex},
  journal = {arXiv preprint arXiv:2402.02675},
  year    = {2024}
}

@article{lee2025verifiabledropout,
  title   = {Verifiable Dropout: Turning Randomness into a Verifiable Claim},
  author  = {Lee, Kichang and Jin, Jaeho and Lee, Sungmin and Ko, JeongGil},
  journal = {arXiv preprint arXiv:2512.22526},
  year    = {2025}
}

@article{you2026seedhijack,
  title   = {Seed Hijacking of {LLM} Sampling and Quantum Random Number Defense},
  author  = {You, Ziyang and Yang, Xiaoke and Fan, Zhanling and Guo, Feng and Zhou, Xiaogen and Lu, Xuxing},
  journal = {arXiv preprint arXiv:2605.08313},
  year    = {2026}
}

@article{coqueret2026randomness,
  title   = {Randomness in Large Language Models: What Researchers Need to Know (and Report)},
  author  = {Coqueret, Guillaume and Llull, Joan and Oswald, Florian and P{\'e}rignon, Christophe and Scheuch, Christoph and Vilhuber, Lars},
  journal = {arXiv preprint arXiv:2607.24372},
  year    = {2026}
}

@article{hochlehnert2025sober,
  title   = {A Sober Look at Progress in Language Model Reasoning: Pitfalls and Paths to Reproducibility},
  author  = {Hochlehnert, Andreas and Bhatnagar, Hardik and Udandarao, Vishaal and Albanie, Samuel and Prabhu, Ameya and Bethge, Matthias},
  journal = {arXiv preprint arXiv:2504.07086},
  year    = {2025}
}

@inproceedings{bouthillier2021accounting,
  title     = {Accounting for Variance in Machine Learning Benchmarks},
  author    = {Bouthillier, Xavier and Delaunay, Pierre and Bronzi, Mirko and Trofimov, Assya and Nichyporuk, Brennan and Szeto, Justin and others},
  booktitle = {Proceedings of Machine Learning and Systems (MLSys)},
  year      = {2021}
}

@article{chen2021codex,
  title   = {Evaluating Large Language Models Trained on Code},
  author  = {Chen, Mark and Tworek, Jerry and Jun, Heewoo and Yuan, Qiming and Pinto, Henrique Ponde de Oliveira and Kaplan, Jared and others},
  journal = {arXiv preprint arXiv:2107.03374},
  year    = {2021}
}

@misc{he2025nondeterminism,
  title        = {Defeating Nondeterminism in {LLM} Inference},
  author       = {He, Horace and {Thinking Machines Lab}},
  howpublished = {Thinking Machines Lab: Connectionism},
  year         = {2025},
  note         = {\url{https://thinkingmachines.ai/blog/defeating-nondeterminism-in-llm-inference}}
}

@inproceedings{kirchenbauer2023watermark,
  title     = {A Watermark for Large Language Models},
  author    = {Kirchenbauer, John and Geiping, Jonas and Wen, Yuxin and Katz, Jonathan and Miers, Ian and Goldstein, Tom},
  booktitle = {Proceedings of the 40th International Conference on Machine Learning (ICML)},
  year      = {2023}
}

@article{kuditipudi2023robust,
  title   = {Robust Distortion-free Watermarks for Language Models},
  author  = {Kuditipudi, Rohith and Thickstun, John and Hashimoto, Tatsunori and Liang, Percy},
  journal = {Transactions on Machine Learning Research},
  year    = {2024}
}

@inproceedings{christ2024undetectable,
  title     = {Undetectable Watermarks for Language Models},
  author    = {Christ, Miranda and Gunn, Sam and Zamir, Or},
  booktitle = {Proceedings of the 37th Conference on Learning Theory (COLT)},
  year      = {2024}
}

@misc{aaronson2022watermark,
  title        = {My {AI} Safety Lecture for {UT} Effective Altruism},
  author       = {Aaronson, Scott},
  howpublished = {Shtetl-Optimized (blog)},
  year         = {2022},
  note         = {\url{https://scottaaronson.blog/?p=6823}}
}

@inproceedings{leviathan2023speculative,
  title     = {Fast Inference from Transformers via Speculative Decoding},
  author    = {Leviathan, Yaniv and Kalman, Matan and Matias, Yossi},
  booktitle = {Proceedings of the 40th International Conference on Machine Learning (ICML)},
  year      = {2023}
}

@article{chen2023speculative,
  title   = {Accelerating Large Language Model Decoding with Speculative Sampling},
  author  = {Chen, Charlie and Borgeaud, Sebastian and Irving, Geoffrey and Lespiau, Jean-Baptiste and Sifre, Laurent and Jumper, John},
  journal = {arXiv preprint arXiv:2302.01318},
  year    = {2023}
}

@article{daliri2024coupling,
  title   = {Coupling without Communication and Drafter-Invariant Speculative Decoding},
  author  = {Daliri, Majid and Musco, Christopher and Suresh, Ananda Theertha},
  journal = {arXiv preprint arXiv:2408.07978},
  year    = {2024}
}

@book{gumbel1954statistical,
  title     = {Statistical Theory of Extreme Values and Some Practical Applications},
  author    = {Gumbel, Emil Julius},
  series    = {National Bureau of Standards Applied Mathematics Series},
  number    = {33},
  publisher = {U.S. Government Printing Office},
  year      = {1954}
}

@inproceedings{maddison2014astar,
  title     = {A* Sampling},
  author    = {Maddison, Chris J. and Tarlow, Daniel and Minka, Tom},
  booktitle = {Advances in Neural Information Processing Systems (NeurIPS)},
  year      = {2014}
}

@inproceedings{aaronson2023certified,
  title     = {Certified Randomness from Quantum Supremacy},
  author    = {Aaronson, Scott and Hung, Shih-Han},
  booktitle = {Proceedings of the 55th Annual ACM Symposium on Theory of Computing (STOC)},
  year      = {2023}
}

@article{liu2025certified,
  title   = {Certified Randomness using a Trapped-Ion Quantum Processor},
  author  = {Liu, Minzhao and Shaydulin, Ruslan and Niroula, Pradeep and DeCross, Matthew and Hung, Shih-Han and Kon, Wen Yu and others},
  journal = {Nature},
  volume  = {640},
  year    = {2025},
  doi     = {10.1038/s41586-025-08737-1}
}

@article{kavuri2025traceable,
  title   = {Traceable Random Numbers from a Non-local Quantum Advantage},
  author  = {Kavuri, Gautam A. and Palfree, Jasper and Reddy, Dileep V. and Zhang, Yanbao and Bienfang, Joshua C. and Mazurek, Michael D. and others},
  journal = {Nature},
  volume  = {642},
  number  = {8069},
  pages   = {916--921},
  year    = {2025},
  doi     = {10.1038/s41586-025-09054-3}
}

@techreport{kelsey2019beacon,
  title       = {A Reference for Randomness Beacons: Format and Protocol Version 2},
  author      = {Kelsey, John and Brand{\~a}o, Lu{\'\i}s T. A. N. and Peralta, Ren{\'e} and Booth, Harold},
  institution = {National Institute of Standards and Technology},
  number      = {NISTIR 8213 (Draft)},
  year        = {2019}
}

@misc{drand,
  title        = {drand: Distributed Randomness Beacon},
  author       = {{League of Entropy}},
  howpublished = {\url{https://drand.love}},
  year         = {2020}
}

@inproceedings{bernstein2008chacha,
  title     = {{ChaCha}, a Variant of {Salsa20}},
  author    = {Bernstein, Daniel J.},
  booktitle = {Workshop Record of SASC 2008: The State of the Art of Stream Ciphers},
  year      = {2008}
}

@inproceedings{bellare1996hmac,
  title     = {Keying Hash Functions for Message Authentication},
  author    = {Bellare, Mihir and Canetti, Ran and Krawczyk, Hugo},
  booktitle = {Advances in Cryptology -- CRYPTO '96},
  year      = {1996}
}

@inproceedings{ghodsi2017safetynets,
  title     = {{SafetyNets}: Verifiable Execution of Deep Neural Networks on an Untrusted Cloud},
  author    = {Ghodsi, Zahra and Gu, Tianyu and Garg, Siddharth},
  booktitle = {Advances in Neural Information Processing Systems (NeurIPS)},
  year      = {2017}
}

@article{shor1997polynomial,
  title   = {Polynomial-Time Algorithms for Prime Factorization and Discrete Logarithms on a Quantum Computer},
  author  = {Shor, Peter W.},
  journal = {SIAM Journal on Computing},
  volume  = {26},
  number  = {5},
  pages   = {1484--1509},
  year    = {1997}
}

@inproceedings{grover1996fast,
  title     = {A Fast Quantum Mechanical Algorithm for Database Search},
  author    = {Grover, Lov K.},
  booktitle = {Proceedings of the 28th Annual ACM Symposium on Theory of Computing (STOC)},
  year      = {1996}
}

@inproceedings{brassard1998quantum,
  title     = {Quantum Cryptanalysis of Hash and Claw-Free Functions},
  author    = {Brassard, Gilles and H{\o}yer, Peter and Tapp, Alain},
  booktitle = {LATIN'98: Theoretical Informatics},
  year      = {1998}
}

@techreport{nist2024fips204,
  title       = {Module-Lattice-Based Digital Signature Standard},
  author      = {{National Institute of Standards and Technology}},
  institution = {U.S. Department of Commerce},
  number      = {FIPS 204},
  year        = {2024}
}

@techreport{nist2024fips205,
  title       = {Stateless Hash-Based Digital Signature Standard},
  author      = {{National Institute of Standards and Technology}},
  institution = {U.S. Department of Commerce},
  number      = {FIPS 205},
  year        = {2024}
}

\clearpage
\onecolumn
\appendix
\section{Additional Experiment Details}
\label{app:details}

\subsection{Dataset}

The corpus consists of the Python source files of a standard Python installation, excluding test directories and files shorter than 500 or longer than 200{,}000 characters. Files are shuffled, and 2\% are held out. A byte-level BPE tokenizer with 8{,}192 entries is trained on the training split. The corpus contains 22.0\,MB of text and 6.70M tokens.

\subsection{Model configurations}

The main model has 4 layers, width 256, 4 attention heads, and a context of 128 tokens (5.29M parameters); the substitute model has 2 layers, width 128, and 4 heads (1.46M parameters). Both models use pre-layer-norm blocks with GELU, learned absolute position embeddings, and tied input and output embeddings. They are trained with AdamW ($\beta=(0.9,0.999)$, weight decay 0.1), a peak learning rate of $3\times10^{-3}$ with 200 warm-up steps (150 for the substitute) and cosine decay to 5\%, gradient clipping at 1.0, and batches of $16\times128$ tokens, for 3{,}000 steps (main model) and 1{,}500 steps (substitute). The substitute reaches a held-out loss of 3.11 nats per token. Training uses JAX on CPU, and all inference in the experiments uses NumPy.

\subsection{Prompts and predicate}

Prompts are drawn without replacement from all \fn{def} header lines in the held-out files that end with a colon, including indented methods; each prompt consists of the 32 tokens ending at that colon. The tokenizer merges the following newline with the indentation of the next line, so the first generated token opens the function body. Calibration and test prompts are disjoint, and the selection and detection experiments use different random draws.

For the selection experiment, the header line and the generated text up to its last newline are dedented together and parsed with the Python \fn{ast} module. A completion succeeds if parsing raises no exception and the body contains at least one non-empty line.

\subsection{Beacon value}

We use drand mainnet (League of Entropy), chain hash {\ttfamily\seqsplit{8990e7a9aaed2ffed73dbd7092123d6f289930540d7651336225dc172e51b2ce}}, round 6613233, with randomness {\ttfamily\seqsplit{08d4fc1562fae6860fb3a780d4c5f060c39984c370384f515ea0e5f7f015c54b}}. Any party can fetch this round from the public drand API and check its signature against the group key of the chain.

\section{Design Choices and the Alternatives They Replace}
\label{app:negative}

Each design choice in \VS{} replaces a natural alternative. We report the comparisons here because they explain the final design.

\textbf{Gumbel-max sampling admits two orders of magnitude fewer alternative tokens than inverse-CDF sampling.} Our first verifier kept the inverse-CDF sampler that inference stacks already use and accepted any token whose interval lay within a tolerance of the public uniform number. At $\delta=0.01$ this accepts $145.9$ tokens per step on average, compared with $1.0065$ for the Gumbel margin test, and at $\delta=0.1$, 71\% of steps are ambiguous, compared with 6.5\% (\cref{sec:results}). The number of acceptable tokens under inverse CDF grows with the support of the distribution (\cref{prop:invcdf}), so the benefit of Gumbel-max sampling increases with the vocabulary.

\textbf{Margins derived from the logit error are more reliable than margins derived from observed slack.} A margin of 1.5 times the largest slack on 32 calibration prompts is tighter than the margin derived from the logit error, but it rejects 14.6\% of compliant fp32-to-bf16 transcripts at $\tau=0.7$ and up to 6.2\% in five other configurations. Slack is a maximum over few near-ties, whereas the logit error is observed at every token, and its estimate changes by less than a factor of two between calibration and test prompts.

\textbf{A safety factor of two brings calibration within the completeness theorem.} The logit error on test prompts exceeds the calibration estimate in 20 of 24 configurations, by up to 44\%. The margin $2\hat\eta/\tau$ already rejects no compliant transcript, because the worst case of \cref{thm:completeness} requires errors of opposite sign on exactly the two logits being compared; with $\kappa=2$, acceptance is guaranteed by the theorem on all test data.

\textbf{Verification is most effective within a precision class.} When a full-precision verifier checks a bf16 prover, the calibrated margin is $0.31$ at $\tau=1.0$, and a worst-case prover reaches a compile rate of 85.4\%, compared with 29.2\% for compliant sampling (\cref{tab:selection}). Within the fp32 class, the margin is below $10^{-4}$ and the two rates coincide.

\textbf{Matching the arithmetic, and not only the precision, gives exact agreement.} At fp32, incremental decoding and a full forward pass select the same token at every position. At bf16, the two round intermediate results differently, which produces logit differences of up to $0.125$ and nonzero slack in 6.2\% to 8.3\% of transcripts; a verifier that reproduces the prover's decoding arithmetic would remove this difference.

\section{Additional Methods and Baseline Details}
\label{app:methods}

\subsection{Commitment}

The commitment is $C=\fn{sha256}(h\,\|\,\fn{json}(c)\,\|\,\fn{sha256}(x_0^{(1)})\,\|\,\cdots)$, where $h$ is the hexadecimal SHA-256 digest of the weight file, $\fn{json}(c)$ is the decoding configuration serialized with sorted keys, and each prompt is hashed as its sequence of token identifiers in 64-bit little-endian form. Request identifiers are the positions of the prompts in the committed list.

\subsection{Key schedule and keyed Gumbel noise}

The batch key is $K=\fn{hmac-sha256}(\beta_e,\ \texttt{"vsamp-v1|"}\,\|\,C)$ and the request key is $K_r=\fn{hmac-sha256}(K,\ \texttt{"req|"}\,\|\,r)$, with $r$ encoded as ASCII decimal. For generated position $t$, ChaCha20 with key $K_r$ and a 16-byte nonce, consisting of a zero 32-bit block counter followed by the zero-based index $t-1$ as a 96-bit little-endian integer, produces $4V$ bytes. These are read as $V$ little-endian unsigned 32-bit integers $x_i$, and
\[
U_i=\frac{x_i+\tfrac12}{2^{32}},\qquad G_{r,t,i}=-\log(-\log U_i).
\]
The offset keeps $U_i$ strictly inside $(0,1)$. Each $U_i$ has 32 bits of resolution, which perturbs the token probabilities of Gumbel-max sampling by at most on the order of $V\cdot2^{-32}$ per step ($2\times10^{-6}$ for $V=8{,}192$).

\subsection{Combining beacons}
\label{app:combine}

The batch key can be derived from several beacons instead of one. Let $\beta^{(1)},\dots,\beta^{(k)}$ be the values of $k$ beacons at their first epochs after the commitment is published, and set
\[
\beta=\fn{sha256}\big(\texttt{"vsamp-beacons|"}\,\|\,\mathrm{id}_1\,\|\,\beta^{(1)}\,\|\,\cdots\,\|\,\mathrm{id}_k\,\|\,\beta^{(k)}\big),
\]
where $\mathrm{id}_j$ names the beacon and the epoch. The rest of the key schedule uses $\beta$ in place of $\beta_e$. The combined value is unpredictable at commitment time if at least one component is unpredictable at that time and no component can be chosen as a function of the others. The second condition holds for beacons whose outputs are determined in advance, such as beacons based on unique signatures and beacons that precommit to their next value; without it, the operator of the last beacon to publish could try many values and keep the one it prefers. Combining a threshold beacon with a quantum-certified beacon protects against a malicious operator of either one and against the quantum attack on signature-based beacons described in \cref{app:pq}.

\subsection{Baselines}
\label{app:baselines}

\paragraph{Inverse-CDF verification.} Tokens are ordered by identifier. For a uniform number $u_t$ and tolerance $\delta$, a token is acceptable if its interval in the cumulative distribution of $\tq_t$ intersects $(u_t-\delta,u_t+\delta)$ and its probability is nonzero. Under logit error $\eta$, interval endpoints move by at most the Kolmogorov distance between the prover's and the verifier's distributions, which is at most $\tfrac12(e^{2\eta/\tau}-1)\approx\eta/\tau$ (\cref{lem:tv}); at equal numerical error, the inverse-CDF tolerance can therefore be about half the Gumbel margin, which reduces the gap reported in \cref{sec:results} by about a factor of two.

\paragraph{Worst-case prover.} The search explores, depth first and in decreasing order of score, every token in $\acc_t(\delta)$ at each step, computed with the verifier's fp64 logits on the current prefix, and it stops at the first complete output that satisfies the predicate or after 1{,}500 nodes.

\paragraph{What existing methods check.} \cref{tab:comparison} summarizes the difference between \VS{} and the methods of \cref{sec:related}: verifiable-inference methods certify the logits, reported seeds allow replay but give no bound on selection, and \VS{} certifies the choice of token.

\begin{table}[h]
\caption{What existing methods check. \VS{} verifies the choice of token with a bound on prover selection, and it composes with methods that verify the logits.}
\label{tab:comparison}
\centering
\small
\begin{tabular}{lccc}
\toprule
Method & Logits & Token choice & Selection bound\\
\midrule
zkLLM~\citep{sun2024zkllm} & \yes & \no & --\\
SVIP~\citep{sun2024svip} & \yes & \no & --\\
TOPLOC~\citep{ong2025toploc} & \yes & \no & --\\
INTELLECT-2 checks~\citep{primeintellect2025intellect2} & \yes & heuristic & none\\
Reported seed & \no & replay only & best of $N$\\
Private quantum generator~\citep{you2026seedhijack} & \no & \no & none\\
\VS{} (ours) & \no & \yes & $e^{\delta n}$\\
\bottomrule
\end{tabular}
\end{table}

\section{Additional Results}
\label{app:results}

\begin{figure}[h]
\centering
\includegraphics{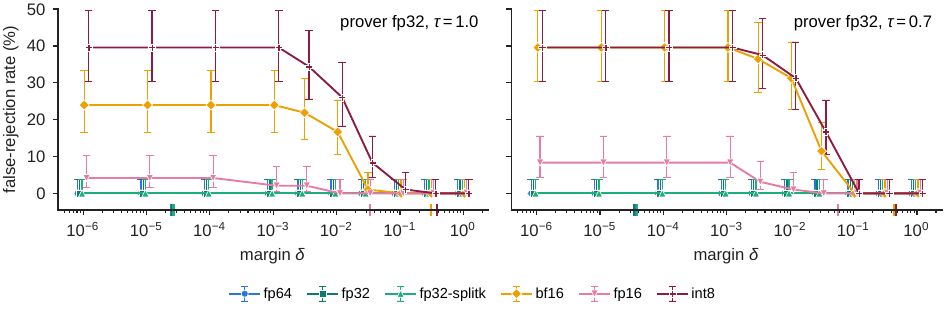}
\caption{False-rejection rate of compliant fp32 transcripts versus margin for both temperatures (96 transcripts per point; error bars are 95\% Wilson intervals). Ticks below the axis mark $\hat\delta$.}
\label{fig:numerics-full}
\end{figure}

\begin{figure}[h]
\centering
\includegraphics{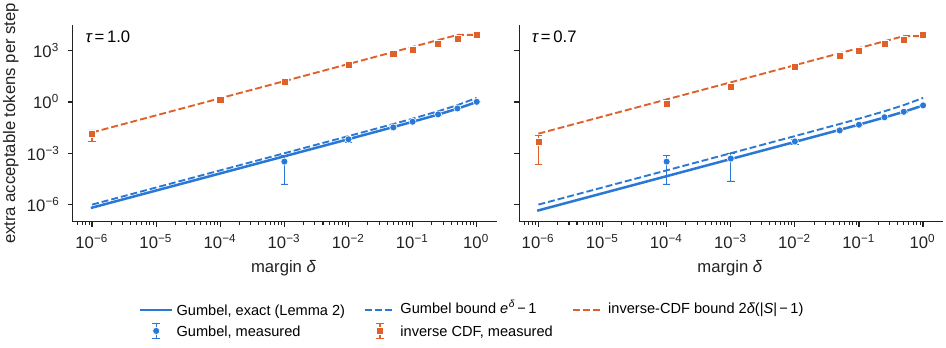}
\caption{Extra acceptable tokens per step versus margin for both temperatures (6{,}144 positions; error bars are 95\% confidence intervals of the mean). Lower temperature concentrates the distribution (mean entropy 1.43 versus 2.84 nats) and reduces ambiguity further.}
\label{fig:ambiguity-full}
\end{figure}

\cref{tab:numerics-full} reports logit error and slack for all 24 prover--verifier--temperature configurations, and \cref{tab:selection-full} adds, for the selection task, the number of accepted outputs that the worst-case prover explored. \cref{fig:numerics-full,fig:ambiguity-full} repeat the two panels of \cref{fig:results} for both temperatures.

\begin{table}[h]
\caption{Logit error and slack for all configurations (96 test transcripts of 64 tokens). Columns as in \cref{tab:numerics}. The margin we recommend, $2\hat\delta$, is covered by \cref{thm:completeness} on all test data.}
\label{tab:numerics-full}
\centering
\small
\setlength{\tabcolsep}{2.4pt}
\begin{tabular}{ll ccccc ccccc}
\toprule
& & \multicolumn{5}{c}{$\tau=1.0$} & \multicolumn{5}{c}{$\tau=0.7$}\\
\cmidrule(lr){3-7}\cmidrule(lr){8-12}
Prover & Verifier & $\hat\eta$ & $\hat\delta$ & Worst & ${>}0$ (\%) & FR (\%) & $\hat\eta$ & $\hat\delta$ & Worst & ${>}0$ (\%) & FR (\%)\\
\midrule
fp32 & fp64 & $1.2\times10^{-5}$ & $2.4\times10^{-5}$ & 0 & 0.0 & 0 & $1.2\times10^{-5}$ & $3.5\times10^{-5}$ & 0 & 0.0 & 0 \\
fp32 & fp32 & $1.3\times10^{-5}$ & $2.5\times10^{-5}$ & 0 & 0.0 & 0 & $1.2\times10^{-5}$ & $3.4\times10^{-5}$ & 0 & 0.0 & 0 \\
fp32 & fp32-splitk & $1.3\times10^{-5}$ & $2.7\times10^{-5}$ & 0 & 0.0 & 0 & $1.3\times10^{-5}$ & $3.8\times10^{-5}$ & 0 & 0.0 & 0 \\
fp32 & bf16 & $1.5\times10^{-1}$ & $3.1\times10^{-1}$ & $3.7\times10^{-2}$ & 24.0 & 0 & $1.5\times10^{-1}$ & $4.4\times10^{-1}$ & $6.7\times10^{-2}$ & 39.6 & 0 \\
fp32 & fp16 & $1.7\times10^{-2}$ & $3.4\times10^{-2}$ & $7.5\times10^{-3}$ & 4.2 & 0 & $2.0\times10^{-2}$ & $5.7\times10^{-2}$ & $1.2\times10^{-2}$ & 8.3 & 0 \\
fp32 & int8 & $1.9\times10^{-1}$ & $3.8\times10^{-1}$ & $1.0\times10^{-1}$ & 39.6 & 0 & $1.6\times10^{-1}$ & $4.7\times10^{-1}$ & $8.9\times10^{-2}$ & 39.6 & 0 \\
bf16 & fp64 & $1.6\times10^{-1}$ & $3.2\times10^{-1}$ & $4.6\times10^{-2}$ & 26.0 & 0 & $1.5\times10^{-1}$ & $4.4\times10^{-1}$ & $9.7\times10^{-2}$ & 35.4 & 0 \\
bf16 & fp32 & $1.6\times10^{-1}$ & $3.2\times10^{-1}$ & $4.6\times10^{-2}$ & 26.0 & 0 & $1.5\times10^{-1}$ & $4.4\times10^{-1}$ & $9.7\times10^{-2}$ & 35.4 & 0 \\
bf16 & fp32-splitk & $1.6\times10^{-1}$ & $3.2\times10^{-1}$ & $4.6\times10^{-2}$ & 26.0 & 0 & $1.5\times10^{-1}$ & $4.4\times10^{-1}$ & $9.7\times10^{-2}$ & 35.4 & 0 \\
bf16 & bf16 & $1.2\times10^{-1}$ & $2.5\times10^{-1}$ & $5.4\times10^{-2}$ & 8.3 & 0 & $1.2\times10^{-1}$ & $3.6\times10^{-1}$ & $6.1\times10^{-2}$ & 6.2 & 0 \\
bf16 & fp16 & $1.6\times10^{-1}$ & $3.1\times10^{-1}$ & $4.9\times10^{-2}$ & 27.1 & 0 & $1.5\times10^{-1}$ & $4.2\times10^{-1}$ & $9.6\times10^{-2}$ & 35.4 & 0 \\
bf16 & int8 & $2.3\times10^{-1}$ & $4.7\times10^{-1}$ & $5.6\times10^{-2}$ & 41.7 & 0 & $2.7\times10^{-1}$ & $7.8\times10^{-1}$ & $8.7\times10^{-2}$ & 44.8 & 0 \\
\bottomrule
\end{tabular}
\end{table}

\begin{table}[h]
\caption{Selection experiment with the mean number of accepted outputs explored by the worst-case prover (96 prompts, 24 tokens).}
\label{tab:selection-full}
\centering
\small
\begin{tabular}{cccc}
\toprule
$\delta$ & Prover success (\%) & Bound $e^{\delta n}p_0$ (\%) & Accepted outputs explored\\
\midrule
$10^{-4}$ & 29.2 & 29.2 & 1.01\\
$10^{-2}$ & 30.2 & 37.1 & 1.14\\
$0.05$ & 38.5 & 96.8 & 1.53\\
$0.10$ & 53.1 & ${>}100$ & 2.43\\
$0.25$ & 80.2 & ${>}100$ & 11.0\\
$0.31$ & 85.4 & ${>}100$ & 21.5\\
\bottomrule
\end{tabular}
\end{table}

\section{Proofs}
\label{app:proofs}

All statements are in the ideal-noise model of \cref{sec:method}. We write $s_{t,i}=z_i/\tau+G_{t,i}$ and $\ts_{t,i}=\tz_i/\tau+G_{t,i}$ for prover and verifier scores.

\begin{proof}[Proof of \cref{thm:completeness}]
Fix $t$ and write $z=z(x_0,y_{<t})$, $\tz=\tz(x_0,y_{<t})$, and $G=G_{t,\cdot}$. Let $\epsilon$ bound the deviation of the logit differences, $|(\tz_{y_t}-\tz_j)-(z_{y_t}-z_j)|\le\epsilon$ for all $j$; an $\eta$-faithful verifier has $\epsilon\le2\eta$ by the triangle inequality. A compliant prover reports the maximizer of its own scores, so $z_{y_t}/\tau+G_{y_t}\ge z_j/\tau+G_j$ for all $j$. For every $j$,
\[
\ts_{y_t}-\ts_j=\frac{\tz_{y_t}-\tz_j}{\tau}+G_{y_t}-G_j \;\ge\; \frac{z_{y_t}-z_j}{\tau}-\frac{\epsilon}{\tau}+G_{y_t}-G_j \;\ge\;-\frac{\epsilon}{\tau}.
\]
Taking the minimum over $j$ gives $\sigma_t\ge-\epsilon/\tau\ge-2\eta/\tau$. The argument holds for every realization of $G$, so acceptance at $\delta\ge2\eta/\tau$ has probability one. The intermediate statement is slightly stronger than the theorem: only errors in logit \emph{differences} matter, so a constant shift of all logits has no effect.
\end{proof}

\begin{proof}[Proof of \cref{lem:ambiguity}]
Write $q=\tq_t$ and $a_i=\log q_i$; adding a constant to all scores does not change $\acc_t(\delta)$, so $\ts_i$ may be replaced by $a_i+G_i$. For independent standard Gumbel variables, $\max_{j\ne i}(a_j+G_j)$ is Gumbel with location $\log\sum_{j\ne i}e^{a_j}=\log(1-q_i)$. Also $a_i+\delta+G_i$ is Gumbel with location $\log(q_ie^{\delta})$, independent of the former. For independent Gumbel variables with locations $\mu_1,\mu_2$ and unit scale, $\Prob[X_1\ge X_2]=e^{\mu_1}/(e^{\mu_1}+e^{\mu_2})$. Therefore
\[
\Prob[i\in\acc_t(\delta)]=\Prob\Big[a_i+\delta+G_i\ge\max_{j\ne i}(a_j+G_j)\Big]=\frac{q_ie^{\delta}}{q_ie^{\delta}+1-q_i},
\]
which is at most $q_ie^{\delta}$ since $q_ie^{\delta}+1-q_i\ge1$. Summing over $i$ and using linearity of expectation gives $\E|\acc_t(\delta)|\le e^{\delta}\sum_iq_i=e^{\delta}$.
\end{proof}

\begin{lemma}[Logit error and distribution distance]
\label{lem:tv}
If $\|\tz-z\|_\infty\le\eta$ then $\mathrm{TV}\big(\mathrm{softmax}(z/\tau),\mathrm{softmax}(\tz/\tau)\big)\le\tfrac12(e^{2\eta/\tau}-1)$, and the Kolmogorov distance between the two distributions in any fixed order is at most the same quantity.
\end{lemma}

\begin{proof}
Let $p=\mathrm{softmax}(z/\tau)$ and $\tq=\mathrm{softmax}(\tz/\tau)$. Each ratio $\tq_i/p_i=e^{(\tz_i-z_i)/\tau}\big/\sum_jp_je^{(\tz_j-z_j)/\tau}$ lies in $[e^{-2\eta/\tau},e^{2\eta/\tau}]$. Hence $\mathrm{TV}=\tfrac12\sum_ip_i|\tq_i/p_i-1|\le\tfrac12\max(e^{2\eta/\tau}-1,1-e^{-2\eta/\tau})=\tfrac12(e^{2\eta/\tau}-1)$. For any threshold $k$ in a fixed order, $|\sum_{i\le k}(p_i-\tq_i)|\le\sum_i(p_i-\tq_i)_+=\mathrm{TV}$.
\end{proof}

\begin{proof}[Proof of \cref{prop:invcdf}]
Let $F_0=0<F_1\le\dots\le F_{|S|}=1$ be the cumulative sums over the support in the fixed order; token $i$ owns $[F_{i-1},F_i)$. It is acceptable iff its interval meets $(u-\delta,u+\delta)$, i.e.\ iff $u\in(F_{i-1}-\delta,F_i+\delta)$. With $u$ uniform on $(0,1)$ this has probability $|(F_{i-1}-\delta,F_i+\delta)\cap(0,1)|\le\tq_i+2\delta$, and the first and last intervals lose at least $\delta$ each to clipping. Summing, $\E[\#\text{acceptable}]\le\sum_i\tq_i+2\delta|S|-2\delta=1+2\delta(|S|-1)$. Interval $i\ge2$ is clipped at $0$ only if $F_{i-1}<\delta$, and interval $i\le|S|-1$ is clipped at $1$ only if $F_i>1-\delta$; neither happens when the first and last tokens have probability at least $\delta$, and with $\delta\le\tfrac12$ the first and last intervals lose exactly $\delta$ each, giving equality.
\end{proof}

\begin{proof}[Proof of \cref{thm:selection}]
Fix any $y\in\V^n$ \emph{before} the noise is drawn. the verifier of \cref{alg:vs} accepts $y$ iff $y_t\in\acc_t(\delta;y_{<t})$ for all $t$, where the acceptance set at step $t$ is computed from the verifier's logits on prefix $(x_0,y_{<t})$---a deterministic function of $y$---and the noise $G_{t,\cdot}$. Because the noise is position-keyed, $G_{1,\cdot},\dots,G_{n,\cdot}$ are independent and none depends on the prefix, so the $n$ events are independent and, by \cref{lem:ambiguity},
\[
\Prob[y\text{ accepted}]=\prod_{t=1}^{n}\Prob\big[y_t\in\acc_t(\delta;y_{<t})\big]\le\prod_{t=1}^{n}e^{\delta}\,\tq(y_t\mid x_0,y_{<t})=e^{\delta n}\,\tq(y).
\]
Summing over all $y$ gives $\E[N_\delta]=\sum_y\Prob[y\text{ accepted}]\le e^{\delta n}$. For a predicate $f$, any strategy that reports an accepted $y$ with $f(y)$ succeeds only if at least one such $y$ exists, so its success probability is at most $\Prob[\exists\,y:\ y\text{ accepted},f(y)]\le\E[\#\{y\text{ accepted}:f(y)\}]=\sum_{y:f(y)}\Prob[y\text{ accepted}]\le e^{\delta n}\sum_{y:f(y)}\tq(y)$. The strategy may depend on the noise in any way; the bound holds because it is a bound on the existence of a suitable $y$.
\end{proof}

\begin{corollary}[Token injection]
\label{cor:injection}
Fix a prefix $y_{<t_0}$, a position $t_0$, and a payload $w=(w_1,\dots,w_k)$, all chosen before the noise at positions $t_0,\dots,t_0+k-1$ is known. Forcing $w$ at those positions is accepted with probability at most $e^{\delta k}\prod_{j=1}^{k}\tq(w_j\mid x_0,y_{<t_0},w_{<j})$. A prover that picks the position or the payload from $m$ options after seeing the noise pays at most a further factor $m$.
\end{corollary}

\begin{corollary}[Multiple commitments]
\label{cor:shopping}
A prover that publishes $m$ commitments for the same requests and reports one of them has selection power at most $m\,e^{\delta n}$.
\end{corollary}

\begin{proof}[Proof of \cref{cor:injection}]
For a fixed prefix, position, and payload, acceptance at the $k$ forced positions is the intersection of $k$ independent events, each bounded by \cref{lem:ambiguity} as in the proof of \cref{thm:selection}; bound the remaining positions by one. If the choice among $m$ options is made after seeing the noise, apply a union bound over the options.
\end{proof}

\begin{proof}[Proof of \cref{cor:shopping}]
The event that some commitment admits an accepted output with $f$ is a union of $m$ events, each with probability at most $e^{\delta n}\Prob_{\tq}[f]$ by \cref{thm:selection}; a union bound gives the claim. No independence across commitments is needed.
\end{proof}

\section{Extensions}
\label{app:extensions}

\paragraph{Variable lengths and several requests.} \cref{thm:selection} fixes the output length $n$. For outputs terminated by an end-of-sequence token, the accepted outputs form a prefix-free set, and the same argument gives $e^{\delta n_{\max}}$. A prover that may truncate at a length of its choosing pays up to a further factor $n_{\max}$. For a predicate on the joint outputs of $R$ requests the factor is $e^{\delta nR}$. By linearity, however, the expected fraction of requests whose reported output satisfies a per-request predicate is inflated by at most $e^{\delta n}$, which is the relevant quantity for reported success rates.

\paragraph{Verifier and prover distributions.} \cref{thm:selection} is stated relative to the verifier's distribution $\tq$. If the verifier is $\eta$-close to the prover on every prefix, then each step ratio $\tq(y_t\mid\cdot)/p(y_t\mid\cdot)$ lies in $[e^{-2\eta/\tau},e^{2\eta/\tau}]$ (proof of \cref{lem:tv}), so $\tq(y)\le e^{2\eta n/\tau}p(y)$, and the selection power relative to the prover's own distribution is at most $e^{\delta n+2\eta n/\tau}$, which is $e^{2\delta n}$ at $\delta=2\eta/\tau$.

\paragraph{Bits of choice.} Let $N_\delta$ be the number of accepted outputs. By Jensen's inequality, $\E[\log_2N_\delta]\le\log_2\E[N_\delta]\le\delta n\log_2e$. With the fp32 margins of \cref{sec:results} ($\delta\le7.6\times10^{-5}$), $\delta n\le0.1$ for outputs of up to about 1{,}300 tokens.

\paragraph{Truncated sampling.} With top-$k$ or nucleus sampling, a natural extension has the verifier enlarge the support to every token that could be in the truncated set under some $\eta$-perturbation of $\tz$ and apply the same margin test there. This preserves the completeness argument, but the ambiguity analysis must account for tokens near the truncation boundary, which we leave to future work.

\section{Post-Quantum Considerations}
\label{app:pq}

Sampling and verification in \VS{} use only symmetric primitives, which already resist quantum adversaries. This section reviews these primitives and gives post-quantum instantiations of the surrounding infrastructure, the beacon and the public log.

\paragraph{Sampling and verification.} The commitment, the key schedule, and the noise use only symmetric primitives: SHA-256, HMAC-SHA256, and ChaCha20 with 256-bit keys (\cref{app:methods}). Shor's algorithm~\citep{shor1997polynomial} does not apply to them. Generic quantum search~\citep{grover1996fast} reduces key-recovery and preimage security from 256 to about 128 bits, and generic quantum collision search~\citep{brassard1998quantum} lowers the collision resistance that makes the commitment binding to no less than about 85 bits, at the cost of a comparably large quantum memory. A deployment that wants a larger margin for the commitment can replace SHA-256 with SHA-384 or SHA-512 without any other change.

\paragraph{Beacon.} The guarantees of \cref{sec:method} require that the beacon value is unpredictable when the commitment is published. For a signature-based beacon this property rests on public-key cryptography. Each drand value is derived from a threshold BLS signature on the round number~\citep{drand}; an adversary that recovers the group secret key from the public key with Shor's algorithm can compute future values, commit after seeing them, and so regain the choice of randomness that the protocol is meant to remove. The NIST beacon draws its values from hardware entropy and signs them with RSA~\citep{kelsey2019beacon}; a quantum adversary cannot predict these values but can forge the signatures that authenticate them. Quantum-certified beacons do not have this weakness in their source of unpredictability, which comes from a Bell test~\citep{kavuri2025traceable} or from a hardness assumption stated against quantum adversaries~\citep{aaronson2023certified,liu2025certified}. A post-quantum deployment should therefore use a certified beacon, a beacon whose outputs are signed with a post-quantum signature scheme such as ML-DSA~\citep{nist2024fips204} or SLH-DSA~\citep{nist2024fips205}, or a combination of beacons as in \cref{app:combine}.

\paragraph{Public log.} The log establishes that a commitment preceded a beacon epoch. If log entries are authenticated with elliptic-curve or RSA signatures, a future quantum adversary can forge entries and backdate a commitment. Signing entries with ML-DSA or SLH-DSA, or anchoring them in a hash chain whose head is widely replicated, keeps the order of events verifiable in the long term.

\paragraph{Timing of attacks.} The two risks differ in when they apply. Predicting a beacon value helps a prover only if the quantum attack is available before the commitment is published, so transcripts produced before such attacks exist are not affected retroactively. Forging signatures on old beacon values or log entries, in contrast, can be attempted at any later time and affects audits of past results. Long-lived records therefore need post-quantum authentication first.

\paragraph{Effect on the analysis.} \cref{thm:completeness,thm:selection} and their corollaries do not change. They assume only that the noise is independent of what the prover fixed before the beacon value appeared, and the choices above determine whether that assumption holds against a quantum adversary.

\section{Deployment Checklist}
\label{app:checklist}

\begin{enumerate}[leftmargin=*,itemsep=1pt]
  \item Publish the commitment $C$ to a timestamped, append-only log, and record the beacon epoch that follows it.
  \item Replace the random source of the sampler with the keyed noise of \cref{app:methods} and keep Gumbel-max sampling. No other change to the serving stack is needed.
  \item Release the beacon round, the commitment, and the transcripts of every committed request with each result.
  \item Let the verifier fix the margin: calibrate $\hat\eta$ for the declared prover stack against the verifier's stack on public calibration prompts, set $\delta=2\kappa\hat\eta/\tau$ with $\kappa=2$, and report $\delta n\log_2e$, the expected bits of prover choice.
  \item For long-lived results or quantum-capable adversaries, use a certified beacon or a combination of beacons, and authenticate log entries with post-quantum signatures (\cref{app:pq}).
  \item Verify in the prover's precision class, where $\delta n\ll1$ and the selection bound is tight.
\end{enumerate}

\end{document}